\documentclass[11pt]{article}
\usepackage[a4paper,textwidth=180mm,top=22mm,bottom=22mm]{geometry}
\usepackage[super,sort&compress]{natbib}
\usepackage{amsmath,siunitx,graphicx,booktabs,microtype,hyperref,xcolor}
\usepackage[normalem]{ulem}
\usepackage{longtable,array,caption}
\usepackage{placeins}
\hypersetup{hidelinks}
\newcommand{\mEh}{\ensuremath{\mathrm{m}E_{\mathrm{h}}}}
\newcommand{\Rmass}{\ensuremath{R_{\mathrm{mass}}}}

\newcommand{\Ginf}{\ensuremath{G_{\mathrm{inf}}}}
\newcommand{\dGK}{\ensuremath{\Delta G_{K}}}

\newcommand{\dCD}{\ensuremath{\delta_{\mathrm{CD}}}}

\title{Understanding the origins of fixed-budget energy gains in sample-based quantum chemistry}
\author{Jiri Brabec\thanks{Corresponding author: jik.jiri@gmail.com}
  \quad Libor Veis\\[0.4em]
  \small J. Heyrovsk\'y Institute of the CAS, v. v. i.,
  Dolej\v{s}kova 2155/3, 182 00 Prague 8, Czech Republic}
\date{}
\begin{document}
\maketitle
\begin{abstract}
Sample-based quantum chemistry uses quantum measurements to select electronic configurations for classical diagonalization. 
We examine how excitation selection, the orbital basis, the final Givens circuit, phase coherence within the excitation sequence, and classical refinement affect the resulting CI energy.
In noiseless simulations, we compare otherwise identical circuits with and without double excitations selected using classical correlation information. We measure the resulting energy lowering after one refinement step at matched sample counts and subspace dimensions.
For \mbox{[2Fe-2S]}, the circuit with 16 double excitations ranked by heat-bath CI excitation weights outperforms all ten random controls. 
With excitations ranked by the target-state 2-RDM, a prespecified orbital-basis rotation lowers the gain for the same \mbox{[2Fe-2S]} target wave function from 15.6 to 0.8~\mEh{}, whereas target natural orbitals raise it to 28.8~\mEh{}. In a fixed orbital basis for stretched $\mathrm{N}_2$, changing the final Givens circuit increases the gain from 7.3 to 28.2~\mEh{} almost entirely by raising the CI energy obtained from the baseline circuit. In Cu$_2$, refinement reduces an initial 16.5~\mEh{} gain to 0.3~\mEh{}. To test whether phase coherence lowers the energy after classical configuration selection and rediagonalization, we remove the phase relations between configurations after each elementary excitation (dephasing). Dephasing changes the sampled distributions, yet six of the seven comparisons with an informed gain above 1~\mEh{} give energies equivalent within 1~\mEh{}. With dephasing after each elementary excitation, the full circuit, including the final Givens circuit, can be sampled classically at polynomial cost per draw. 
These gains are properties of the complete calculation, not the target state alone, and attributing them to state preparation requires a control for each step.
\end{abstract}

\section{Introduction}\label{sec:intro}

For a proper understanding of the chemical properties of molecular systems,
we need accurate descriptions of their electronic structure.
In the most challenging cases, the electrons are strongly correlated, and many electronic configurations contribute substantially to the wave function.
Within the configuration interaction (CI) approach, identifying
the determinants needed for an accurate description can be difficult.
The resulting non-optimal determinant space may be large, making Hamiltonian diagonalization more demanding than necessary.\cite{Sherrill1999CI}

Classical selected configuration interaction (SCI) methods
address this cost by iteratively selecting important configurations
and diagonalizing the Hamiltonian in the resulting spaces.
Selection criteria use estimates of CI coefficients, energy
contributions or Hamiltonian couplings, while candidate configurations
can be generated deterministically or stochastically.\cite{Prentice2023SCI}
Representative approaches include configuration interaction
using a perturbative selection made iteratively (CIPSI), adaptive
sampling CI (ASCI) and heat-bath CI (HCI).\cite{Huron1973CIPSI,Tubman2016ASCI,Holmes2016HCI}
The variational calculation can be supplemented by a
perturbative correction for configurations outside the selected
space.\cite{Sharma2017SHCI}

More recently, quantum computers have also been utilized for these problems, with the aim of achieving the quantum advantage.
Quantum-selected configuration interaction (QSCI) and
sample-based quantum diagonalization (SQD) use measurements of
a quantum state to identify electronic configurations for classical Hamiltonian diagonalization. \cite{Kanno2026QSCI,RobledoMoreno2024SQD}
Measurement of orbital occupations yields Slater determinants.
Diagonalizing the Hamiltonian in their span then gives the energy.
The sampled configurations define the CI space, while their
coefficients are determined by the classical diagonalization.
The most important question is therefore how effectively quantum sampling identifies configurations that contribute to the energy.

SQD has been already demonstrated on larger molecular systems, like iron-sulfur clusters using quantum samples combined with large classical diagonalizations.
The implementation of Robledo-Moreno et al.\ also uses
self-consistent configuration recovery to correct samples with
incorrect electron numbers and constructs multiple determinant
subspaces for diagonalization.\cite{RobledoMoreno2024SQD}
Related developments include sample-based Krylov quantum
diagonalization, which obtains configurations by sampling
time-evolved states.\cite{SKQD2025}
Device errors change which determinants are sampled, while the
diagonalization preserves an upper bound to the ground-state
energy.\cite{Kanno2026QSCI,RobledoMoreno2024SQD,VaqueroSabater2026NoiseRecovery}

Yet a lower energy does not by itself tell us what exactly state preparation has contributed. With finitely many samples, even an exact ground-state distribution need not provide the most useful determinant set.\cite{Reinholdt2025CriticalQSCI} Classical refinement can discard sampled determinants or add others through Hamiltonian couplings.\cite{Holmes2016HCI,Sharma2017SHCI} Recent work has examined circuit initialization,\cite{Jones2026LUCJInitialization} classical determinant ranking,\cite{Nie2026LearningToRank} and the need to control subspace size and measurement basis in quantum sampling.\cite{vanRossum2026ImprovedSampling} Sampling one prepared state in several orbital frames can also reveal additional determinants.\cite{Okuno2026RotatedFrame} The orbital basis also matters, as it changes the determinant expansion of a wave function without changing the physical state.\cite{Alcoba2016Compact} Natural orbitals and orbital optimization can lower energies in truncated CI\cite{Lowdin1955NaturalOrbitals,Yao2021OrbitalOptimization,ZhangOtten2026CoreOrbitals} and improve initial-state overlap,\cite{Ollitrault2024Overlap} but need not increase the gain from circuit sampling. One might expect circuit sampling to provide a global view of the important determinants, which the coupling-driven refinement then only explores locally. Whether this is the case is precisely what our controls test. Specifically, we ask how informed excitation selection and coherence during state preparation affect this gain within a given orbital basis and classical refinement procedure. Our refinement is a selected-CI step applied to the sampled determinant set, which involves heat-bath screening generating candidate determinants, a first-order Epstein-Nesbet estimate ranks them, and a subspace of fixed size retains the configurations with the largest estimated energy contributions.\\

\begin{figure}[tbp]
\centering
\includegraphics[width=\linewidth]{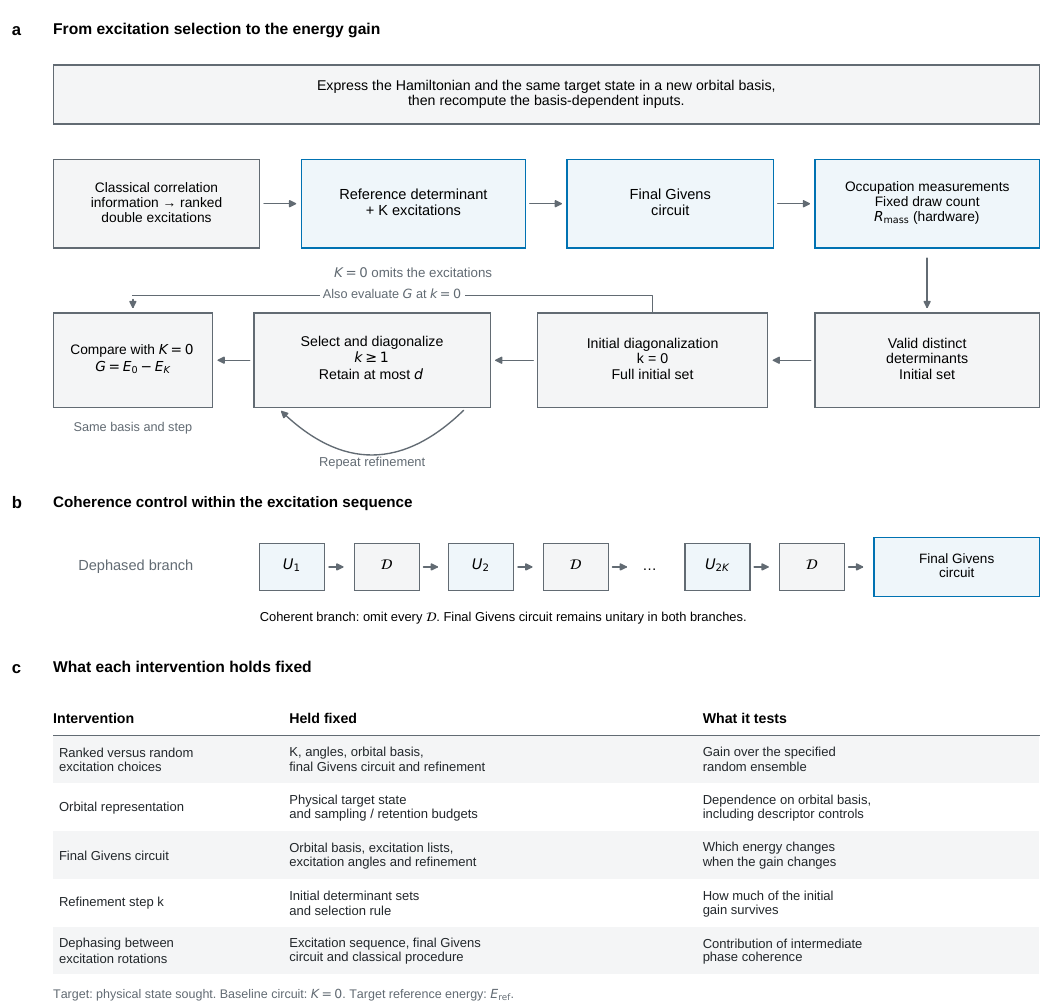}
\caption{\textbf{Finite budgets and controlled interventions in sample-based quantum chemistry.}
\textbf{a}, $K$ counts the selected double excitations in the circuit, and $k$ counts the subsequent classical refinement steps. The complete sampled set is diagonalized at $k=0$, and at most $d$ determinants are retained from $k=1$.
\textbf{b}, The coherence control uses two elementary opposite-spin rotations per spatial excitation. Dephasing $\mathcal D$ follows every rotation, including the last. The common final Givens circuit remains unitary in both branches.
\textbf{c}, Fixed quantities and tested changes in the five interventions.}
\label{fig:workflow}
\end{figure}

In this work, we address this question for three test systems with different correlation character, \mbox{[2Fe-2S]}, where strong correlation extends over most of the active space, Cu$_2$, which is dominated by dynamic correlation around a single leading determinant, and stretched $\mathrm{N}_2$, a small benchmark whose strong correlation is confined to the six orbitals of the dissociating triple bond and can be calculated exactly by FCI.
We measure the energy lowering obtained by adding double excitations selected using classical correlation information to an otherwise identical baseline circuit. The principal rankings use the two-particle reduced density matrix of the target state. 
Figure~\ref{fig:workflow}a shows how excitation selection and circuit sampling supply the determinant set for classical diagonalization and refinement. Our main comparisons use simulated circuit samples, with equal sample counts and subspace dimensions after one selected configuration-interaction refinement step. We use random excitations to test the value of informed selection and orbital transformations to change the representation of the same correlated target state. To test coherence within the excitation sequence, we remove phase coherence between electronic configurations (dephasing) after each elementary excitation rotation while keeping the final Givens circuit unitary in both calculations (Fig.~\ref{fig:workflow}b). Measurements on quantum hardware complement these simulations by tracking how the [2Fe-2S] sampling distribution changes with the two-qubit gate count. \\

We find that informed excitation selection improves energies in [2Fe-2S], but, for the same target state, the gain can increase in natural orbitals or nearly disappear under a prespecified orbital transformation. Even orbital rotations that closely preserve the accessible fraction of excitation weight and the share carried by the highest-ranked double excitations can change the gain. In one N$_2$ basis, changing only the final Givens circuit raises the gain from 7.3 to 28.2~\mEh{} by worsening the baseline, while the refined CI energy obtained from the informed circuit remains nearly unchanged. Classical refinement can also largely remove a gain already present in the sampled determinant set.

\FloatBarrier

\section{Methods}\label{sec:methods}

\subsection{Sampling and selected-CI refinement}\label{sec:sampling}

We distinguish the correlated target state, the state prepared by the circuit and the CI wave function obtained by classical diagonalization (Fig.~\ref{fig:workflow}a). The target state provides the reference energy $E_{\mathrm{ref}}$ and the target-state density matrices. The state prepared by the circuit determines the probabilities of sampling individual determinants. Classical diagonalization then determines a CI wave function in the sampled space, using Hamiltonian matrix elements rather than the measured frequencies to obtain its coefficients. Refinement updates this determinant space using the current CI wave function. The circuit state and the resulting CI wave function need not coincide with the target state.

\paragraph{Sampled spaces and classical refinement.}

We evaluate the noiseless circuit state by applying the circuit
operations successively to determinant amplitudes in the fixed
$(N_\alpha,N_\beta)$ sector, obtain configuration probabilities as
their squared magnitudes, and sample configurations with replacement
(Supplementary Methods~7).
Thus, noiseless simulation removes device error while retaining the finite sampling budget used to select determinants.

Each qubit encodes the occupation of one spin orbital (Jordan-Wigner mapping), so a measured bitstring corresponds to one Slater determinant. For both hardware measurements and simulated samples, we retain only bitstrings with the required numbers of $\alpha$ and $\beta$ electrons. We call the proportion of draws that pass this filter the valid fraction. Distinct valid configurations form the initial determinant set. At $k=0$, we diagonalize the complete set without limiting the subspace dimension. Sampling probabilities determine which configurations appear at a finite draw count. 
Measured frequencies do not weight their contributions in the
diagonalization. They describe the circuit state, whereas the lowest
eigenvector of the Hamiltonian in the sampled space already provides
the variationally optimal coefficients. The sample therefore is used 
only to select the subspace.
Within each comparison, the $K=0$ and $K>0$ calculations use the same approach for forming the initial set.\\

At each refinement step $k\ge1$, we select a space of $d$ determinants, the subspace dimension, using the current CI wave function, $|\Psi\rangle=\sum_I c_I|I\rangle$. Candidate determinants are generated by heat-bath screening:\cite{Holmes2016HCI} from each determinant $I$ with $|c_I|\ge5\times10^{-4}$, we keep the connected determinants $D$ with $|H_{DI}\,c_I|\ge2\times10^{-4}~E_{\mathrm h}$, where $H_{DI}=\langle D|\hat H|I\rangle$. This product criterion involves no energy denominators (Supplementary Methods~7). We rank each candidate outside the current space by the magnitude of its first-order Epstein-Nesbet coefficient,
\[
\left|\frac{\langle D|\hat H|\Psi_{\mathrm{scr}}\rangle}{E-H_{DD}}\right|,
\]
where $E$ is the current variational energy and $|\Psi_{\mathrm{scr}}\rangle$ is $|\Psi\rangle$ restricted to the determinants that pass the coefficient cutoff. In evaluating this expression, we replace $E-H_{DD}$ by $\min(E-H_{DD},-0.02~E_{\mathrm h})$. Determinants already in the space are ranked by $|c_I|$. We retain the $d$ largest values across existing and new determinants and rediagonalize. Existing determinants can be discarded, so successive spaces need not be nested.\\

Because the sampled determinant spaces generally do not span complete
configuration state functions, the lowest eigenvector of $\hat H$ can be
spin-contaminated or collapse to a different multiplicity, and we
therefore diagonalize $\hat H+5~E_{\mathrm h}[\hat S^2-s(s+1)]$
and evaluate the energy and $\langle S^2\rangle$ of up to three of its lowest eigenvectors. Among those satisfying $|\langle S^2\rangle-s(s+1)|<0.1$, we select the vector with the lowest physical energy. If none meets this tolerance, the solver selects the vector with the lowest physical energy among these roots. Reported variational energies are expectation values of $\hat H$ in this normalized vector, so the spin penalty does not enter energies or gains. The selected vector need not minimize $\hat H$ within the determinant set.

\paragraph{Energy gains and comparison conditions.}

For a circuit containing $K$ selected double excitations, we define the gain after $k$ classical refinement steps as
\begin{equation}
G(K,k) \;=\; E_{K=0}(k) - E_K(k).
\label{eq:G}
\end{equation}
Here $E_K(k)$ is the variational energy obtained by the procedure above, and the $K=0$ circuit retains the same final Givens circuit. We call the $K=0$ circuit the \textit{baseline circuit} and $E_{K=0}(k)$ the \textit{baseline energy}. We compare energies at the same draw count and refinement step, with positive $G$ indicating improvement.\\

Unless noted otherwise, gains refer to $k=1$. We write $\Ginf$ for the gain from ranking excitations with the two-particle reduced density matrix (2-RDM) of the target state. Its excess over ten random circuits is $\dGK=\Ginf-\langle G_{\mathrm{rnd}}\rangle$, where $G_{\mathrm{rnd}}$ denotes the gain from a random circuit.
We call the difference between a variational energy and $E_{\mathrm{ref}}$ its residual energy, or residual. The baseline residual is $\varepsilon_0=E_{K=0}(k=1)-E_{\mathrm{ref}}$.

Unlike the configuration-recovery and batching procedure of the cited sample-based quantum diagonalization implementation,\cite{RobledoMoreno2024SQD} we use each sample as one set of distinct valid determinants, without frequency weights or configuration recovery. Subsequent comparisons use the same subspace dimension, screening thresholds, number of refinement steps, spin treatment and root selection. Figure~\ref{fig:workflow}c identifies quantities held fixed when varying excitation choice, orbital representation, the final Givens circuit, refinement or dephasing. 
Supplementary Methods~1 describes the single-determinant, exact-state-sampling and largest-amplitude initial determinant sets used for comparison.

\subsection{Excitation selection and coherence controls}\label{sec:circuits}

We rank spatial double excitations using either CI coefficient magnitudes or spin-summed 2-RDM elements. We then compare ranked and control excitation lists within specified circuit constructions. A double excitation $(p,q)\to(r,s)$ comprises the two single excitations $p\to r$ and $q\to s$ between spatial orbitals.

\paragraph{Excitation rankings.}

For a double excitation $(p,q)\to(r,s)$, we define the excitation weight
\begin{equation}
T_{pq\to rs} \;=\; \sum_{(D,D')} |c_D|\,|c_{D'}| .
\label{eq:tweight}
\end{equation}
The sum includes unordered pairs of distinct determinants connected by any spin realization of the excitation. Counting each pair once combines both excitation directions, and taking coefficient magnitudes removes their relative signs.

For the HCI ranking of [2Fe-2S], we use an HCI wave function of 269\,832 determinants stored as $|c_D|^2$.\cite{Holmes2016HCI,Sharma2017SHCI} To limit the cost of evaluating $T$, we require at least one determinant of each pair to belong to the 4000 largest-weight determinants, which carry 87.5\% of the total weight. Its partner can lie anywhere in the complete expansion. Broken-pair opposite-spin, same-spin and pair excitations contribute 74\%, 22-23\% and 3-4\% of the summed weight, respectively. Circuit rankings retain the opposite-spin broken-pair and pair classes. Before sorting by $T$, we merge double excitations that differ only in direction or the order of the two single excitations. We call a double excitation accessible if it acts on the reference determinant. The largest unrestricted $T$ values instead connect excited determinants and are inaccessible from that reference determinant.\\

For an independent CI ranking of [2Fe-2S], the selected-CI ranking, we grew a selected-CI wave function from Hartree-Fock to 20\,000 determinants in six steps. Its 4000 largest-weight determinants contain 98.99\% of the norm. We evaluate equation~\eqref{eq:tweight} with the same restriction on one determinant and unrestricted choice of its partner within this expansion.

A density-matrix ranking avoids constructing an explicit determinant expansion. For the density matrix renormalization group (DMRG) ranking, we use spin-summed elements with the convention
\begin{equation}
G^{(2)}_{ij,kl} \;=\; \tfrac12 \sum_{\sigma\tau}\,\langle a^\dagger_{i\sigma}\, a^\dagger_{k\tau}\, a_{l\tau}\, a_{j\sigma}\rangle .
\label{eq:g2}
\end{equation}
The double excitation comprising $p\to r$ and $q\to s$ has element
\begin{equation}
\Gamma_{pq,rs} \;=\; \sum_{\sigma\tau}\,\langle a^\dagger_{r\sigma}\, a^\dagger_{s\tau}\, a_{q\tau}\, a_{p\sigma}\rangle \;=\; 2\,G^{(2)}_{rp,sq} ,
\label{eq:gamma}
\end{equation}
and excitation weight $|\Gamma_{pq,rs}|$. We sum over both spin indices before taking the magnitude. For a real 2-RDM, exchanging the two single excitations or reversing both leaves this magnitude unchanged, so we retain one representative index arrangement. We exclude elements below $10^{-12}$ and those with no occupation change.

We check the normalization through $\sum_pG^{(2)}_{pp,rs}=\tfrac12(N-1)\gamma_{rs}$, where $\gamma_{rs}=\sum_\sigma\langle a^\dagger_{r\sigma}a_{s\sigma}\rangle$. %
Both $T$ and $\Gamma_{pq,rs}$ probe double-excitation transitions. Each connected determinant pair contributes $|c_D||c_{D'}|$ once to $T$. In $\Gamma_{pq,rs}$ the signed matrix elements are summed over spin, so a pair excitation enters twice. The evaluated weights also use different correlated descriptions and a truncated sum for $T$, so we assume no numerical inequality between them.

\paragraph{Circuit construction.}

The $K=0$ circuit consists of the final Givens circuit alone. It applies a one-particle orbital transformation to the reference determinant using Givens rotations.\cite{Kivlichan2018LinearDepth} We rank occupied-virtual pairs by $|t_{ii}^{aa}|$ from converged coupled-cluster singles-and-doubles (CCSD) for N$_2$ and Cu$_2$, or second-order M\o{}ller-Plesset perturbation theory (MP2) for [2Fe-2S], where CCSD does not converge. We apply the five largest disjoint pairs in both spin sectors with angles $\theta=\arctan\sqrt{|t_{ii}^{aa}|}$. The pair-excitation coefficient relative to the reference determinant is then $\tan^2\theta=|t_{ii}^{aa}|$.

The full spin-free construction exponentiates $E_{rp}E_{sq}-(E_{rp}E_{sq})^\dagger$, where $E_{rp}=\sum_\sigma a^\dagger_{r\sigma}a_{p\sigma}$. This generator commutes with $\hat N$, $\hat S_z$ and $\hat S^2$. The hardware-realizable construction instead applies two rotations, each exciting one $\alpha$ and one $\beta$ electron. They correspond to the two assignments of the single excitations to spin and are implemented as four-qubit double-excitation blocks.\cite{Yordanov2020DoubleExc} The spin-free generator and each elementary rotation use $\theta_0=0.15$~rad.

The two opposite-spin rotations commute unless the two single excitations share an orbital, in which case they are applied in a fixed order (Supplementary Table~11).

In both constructions, $K$ counts selected double excitations, not excited determinants. Each excitation acts on the support produced by the preceding operations. Excitation and de-excitation terms can therefore populate higher excitation ranks and produce many more than $K$ determinants. The final Givens circuit follows the entire excitation sequence and defines the measurement basis. This construction differs from adding unitary cluster Jastrow (UCJ) layers\cite{Motta2023LUCJ} and from the low-depth circuit ansatz combining fermionic Gaussian transformations with nearest-neighbour phase coupling.\cite{DallaireDemers2019LDCA} \textit{We deliberately did not use the local UCJ ansatz of the cited sample-based quantum diagonalization implementation.}\cite{RobledoMoreno2024SQD} Adding one selected double excitation at a time to an otherwise unchanged circuit lets us study the effect of increasing $K$ in a controlled way.

\paragraph{Excitation controls.}

We use five controls to separate the effects of phases, accessibility
and excitation selection. By phases we mean the complex arguments of
the configuration amplitudes in the circuit state,
$a_I=|a_I|\,e^{i\varphi_I}$, which generalize the signs of real CI
coefficients and control how amplitudes interfere during state
preparation. In our constructions all gates are real, so the amplitudes are real and the relevant phases are relative signs.
The phase-only control applies an occupation-diagonal phase factor after the last operation that mixes determinants. It leaves occupation probabilities unchanged and, with the same draw stream as the circuit without this phase factor, gives identical sampled determinants and gain. The inaccessible high-weight control selects the globally largest $T$ values without requiring that the excitations act on the reference determinant.

For the HCI random ensemble, we replace the ranked excitations one at a time. A pair excitation moves both electrons from one spatial orbital to another, and pair-excitation steps are replaced by pair excitations. At other steps, we draw the two occupied-to-virtual single excitations independently, so coincident single excitations remain possible. Previously used excitations are excluded.

We also seek random excitations that act on a similar number of configurations as the ranked excitation, within a factor of two. This target is not always met (Supplementary Methods~2). Each ensemble contains ten independently generated circuits.

These controls compare excitation selection within sampled circuits. Uniform random sampling of determinants addresses a different question.\cite{vanRossum2026ImprovedSampling} Our ranked and random circuits sample prepared states at the same draw count. With a common fixed baseline, the $K=0$ energy cancels in $\dGK=\Ginf-\langle G_{\mathrm{rnd}}\rangle$. This contrast measures informed excitation selection against its circuit control, rather than against uniform configuration sampling. Supplementary Methods~2 also defines the operator-order and direct-initialization controls.

\paragraph{Coherent and dephased propagation.}

We test phase coherence between electronic configurations by comparing coherent propagation with dephasing in the occupation-number basis. Both calculations use the same excitation sequence. Each spatial double excitation is implemented by two elementary rotations, each moving one $\alpha$ and one $\beta$ electron. This gives $2K$ operations $U_t$ at $\theta_0=0.15$~rad (Fig.~\ref{fig:workflow}b).

Complete dephasing in the determinant basis is defined by
\begin{equation}
\mathcal{D}(\rho)
= \sum_x |x\rangle\langle x|\,\rho\,|x\rangle\langle x|.
\label{eq:dephasing-map}
\end{equation}
This operation preserves the determinant probabilities
$\langle x|\rho|x\rangle$ and removes all off-diagonal
matrix elements in this basis.

In the coherent calculation, we propagate determinant amplitudes. In the dephased calculation, we start with unit population on the reference determinant and update probabilities after each elementary rotation according to
\begin{equation}
P_{t+1}(x') \;=\; \sum_x P_t(x)\,\bigl|\langle x'|U_t|x\rangle\bigr|^2,
\label{eq:deph}
\end{equation}
where $P_t(x)$ is the population of determinant $x$ after $t$ rotations. This replaces the state by a mixture in the occupation-number basis after every elementary excitation rotation, including the last.\\

We then apply the common final Givens circuit unitarily in both calculations. In the dephased calculation, it acts on each determinant of the mixture without further dephasing between its rotations. For a pair excitation, we retain dephasing between the two identical elementary rotations, so they cannot be replaced by one rotation of angle $2\theta_0$. Particle number and $S_z$ are conserved, but the dephased mixture need not be spin-pure. The reported $\langle S^2\rangle$ values describe the variational states obtained from the sampled configurations, not this mixture. The two $K=0$ calculations agree bit for bit. We sample the dephased distributions with the same sample counts and sampling seeds as their coherent partners and use the same classical settings. The resulting sampled determinant sets and the candidate spaces explored during refinement can differ.

Equation~\eqref{eq:deph} describes a classical Markov chain over determinants, in which a trajectory holds one determinant and moves to its partner determinant with probability $\sin^2\theta_0$ at each elementary rotation that acts on it. The final Givens circuit maps the resulting determinant to a Slater determinant in rotated orbitals, whose occupations can be sampled classically at polynomial cost.\cite{Sun2023FermionSampling} The dephased branch is therefore an explicit classical sampler for this circuit family.

\paragraph{Distribution and sampled-set comparisons.}

We compare the exact distributions after the common final Givens circuit, without amplitude or probability pruning. The largest dephased support in these comparisons contains fewer than $2.5\times10^4$ determinants. Total variation distance (TVD) and Jensen-Shannon divergence are evaluated on the union of the two supports, using natural logarithms for the latter. The reported machine-nonzero support includes all determinants with positive probability in double precision. 
Supplementary Methods~3 describes the comparison of sampled determinant sets and the shared-set controls.

\subsection{Orbital representation and correlation descriptors}\label{sec:orbitals}\label{sec:natural}

We vary the orbital representation to test both whether changing how the excitation weight is distributed over the leading excitations changes the gain and whether preserving that distribution preserves the gain.

\paragraph{Descriptors and orbital transformations.}

For a fixed orbital basis, target state and reference determinant, we define $A=W_{\mathrm{acc}}/W_{\mathrm{tot}}$. Here $W_{\mathrm{tot}}=\sum_c w_c$ is the total excitation weight, where $w_c$ is $T$ or $|\Gamma|$ of double excitation $c$, depending on the ranking source, and $W_{\mathrm{acc}}$ is the sum over accessible excitations. The top-$K$ weight share $C_K$ is the fraction of $W_{\mathrm{acc}}$ carried by the $K$ accessible excitations with the largest weights. In the cross-system comparison, the same 2-RDM supplies the ranking and both descriptors. We characterized all three systems and recorded the proposed association between $C_K$ and the gain from ranked excitations before the Cu$_2$ and N$_2$ selection calculations.

We report $f=\dGK/\varepsilon_0$ to compare gains relative to each system's baseline residual. We introduced this normalization after the system-specific calculations, separately from the initial $C_K$ hypothesis.

We construct real orbital transformations $U=\exp(\kappa)$ with antisymmetric $\kappa$. They mix spatial orbitals only within blocks of equal spin-resolved reference occupation $(n_\alpha,n_\beta)$ and act identically in both spin sectors. Expressing the molecular integrals, reduced density matrices and correlated target wave function in this new basis preserves the reference determinant and physical target state, including its energy and natural occupations. It can nevertheless change the excitation ranking and the state prepared by the circuit.

For the reported block-constrained transformations, contractions of the transformed integrals and density matrices change the target energy by at most $3\times10^{-13}~E_{\mathrm h}$, and natural occupations by at most $3\times10^{-15}$. The respective acceptance limits were $10^{-8}~E_{\mathrm h}$ and $10^{-9}$.

\paragraph{Orbital paths and matched rotations.}

We fixed the [2Fe-2S] orbital path before computing the selected-CI gains. For Cu$_2$, we designed the path using a CCSD 2-RDM. For both systems, we evaluated the acceptance criteria with the converged target 2-RDMs (Supplementary Methods~4). For N$_2$, the orbital path is defined by the stored generator $\kappa$ supplied with the data. Along this path, $C_{16}$ evaluated with the full configuration-interaction (FCI) 2-RDM decreases from 0.61 to 0.20, while $A$ changes from 0.44 to 0.41. Descriptors in transformed bases use FCI for N$_2$, DMRG at bond dimension $M=6000$ for [2Fe-2S] and DMRG at $M=5000$ for Cu$_2$.

The paths are $U(\lambda)=\exp(\lambda\kappa)$. We evaluate N$_2$ at $\lambda=0$, 0.25, 0.5, 0.75 and 1, and Cu$_2$ and [2Fe-2S] at 0, 0.5 and 1. 

To separate descriptor changes from other consequences of an orbital rotation, we also construct rotations that keep $A$ and $C_{16}$ within specified tolerances while approximately matching the generator norm of the corresponding path endpoint. The allowed deviations are 2\% for $A$ and 3\% for $C_{16}$. Target-matched rotations use FCI descriptors for N$_2$ and $M=6000$ DMRG descriptors for [2Fe-2S]. CCSD-matched rotations instead use CCSD descriptors during construction. Supplementary Methods~4 gives the objective functions and optimization settings.

Random rotations provide a comparison at fixed rotation magnitude. We draw directions uniformly in the same block-constrained generator space and scale them to a fixed norm. The generators and their seeds are deposited.

\paragraph{Final Givens circuit in a transformed basis.}

Changing the orbital basis also requires a choice of how to define the final Givens circuit. For transformed N$_2$ bases, we compare three complete definitions: recomputing it from pair amplitudes, retaining its original parameters or expressing the original one-particle unitary in the new basis. If this unitary is $V$, it becomes $V'=U^{\mathsf T}VU$.

We lift this transformation to determinant space through orbital-overlap minors and check orthogonality. Its Givens decomposition has reconstruction error $3\times10^{-16}$. We also test an approximation retaining only the five rotations with the largest absolute angles, in their original application order, which has maximum matrix-element error 0.23. The circuit variants share the random excitation lists and draw streams. Supplementary Table~20 reports their results and rotation angles. 

\paragraph{Natural orbitals.}

We construct target natural orbitals from the spin-summed one-particle reduced density matrix (1-RDM) of the FCI state for N$_2$ and the DMRG states at $M=6000$ for [2Fe-2S] and $M=5000$ for Cu$_2$. Diagonalizing this matrix gives the natural occupations and orbitals, which we order by decreasing occupation. The reference determinant occupies the natural orbitals with the largest occupations. These transformations can mix the original occupied and virtual spaces and therefore lie outside the block-constrained family described above.

We transform the molecular integrals, target density matrices and correlated wave function consistently, then recompute the excitation ranking, descriptors and final Givens circuit. The target energy and natural occupations are preserved to within $4.6\times10^{-13}~E_{\mathrm h}$ and $6\times10^{-15}$, respectively. 

Approximate natural orbitals use unrelaxed CCSD and MP2 1-RDMs and, for [2Fe-2S], selected-CI 1-RDMs. They supply only the orbital basis, while the target 2-RDM still supplies the ranking and descriptors. Supplementary Methods~5 gives the inclusion criterion, the proxy calculations and the orbital-entropy analysis.

\subsection{Statistical analysis}\label{sec:statistics}

Repeated ranked-circuit and FCI-sampling results are means over five
sampling repetitions and carry their sample standard deviation, whereas
random-control means carry the standard deviation over ten independently
constructed circuits. Results from a single sampling repetition are
descriptive. For the coherence comparison, we form the paired difference
$\delta_i=G_{\mathrm{coh},i}-G_{\mathrm{deph},i}$ within each sampling
repetition, exclude the pilot repetition, and report Student 90\%
confidence intervals of the paired mean. We assess equivalence with two
one-sided tests, requiring the complete interval to lie within
$\pm1.0$~\mEh{}, a margin below
$1~\mathrm{kcal\,mol^{-1}}$.\cite{Schuirmann1987TOST,Lakens2017TOST}
The rule limiting this analysis to comparisons with $\Ginf>1.0$~\mEh{}
was introduced after some gains were known, so we treat the equivalence
analysis as exploratory. Selected-CI energies are recorded to
0.1~\mEh{}, displayed zeros reflect rounding, and statistical tests use
values before rounding. Standard errors of $\dGK$ and $f$ are given in
Supplementary Methods~6.

\subsection{Systems and computational details}\label{sec:systems}

\paragraph{Systems and reference calculations.}

For [2Fe-2S], we use the published active space of 30 electrons in 20 spatial orbitals,\cite{Sharma2014FeS} with $E_{\mathrm{core}}=0$. We report residual energies relative to $E_{\mathrm{ref}}=-116.6056~E_{\mathrm h}$.

The Cu$_2$ active space contains 22 electrons in 30 spatial orbitals of Cu 3d and 4s character. We obtained separate singlet and triplet geometries and Kohn-Sham orbitals with B3LYP/def2-TZVP.\cite{Becke1993B3LYP,Lee1988LYP,Weigend2005Def2} The Cu-Cu distances are 2.292 and 2.712~\AA{}, respectively, so the reported singlet-triplet gap is adiabatic. We partitioned the virtual orbitals using an atomic valence active space (AVAS) projection onto the Cu 3d subspace,\cite{Sayfutyarova2017AVAS} then localized the occupied block and each of the two virtual blocks separately using the Foster-Boys algorithm.\cite{FosterBoys1960} A complete-active-space CI (CAS-CI) integral transformation generated the active-space integrals from these fixed orbitals, without further orbital optimization.

We obtained the [2Fe-2S] and Cu$_2$ target states with DMRG in MOLMPS at bond dimensions $M=6000$ and $M=5000$, respectively.\cite{Chan2011DMRG,Brabec2021MOLMPS} Within each system, the singlet and triplet calculations used the same sweep schedule and orbital-ordering procedure. The DMRG reference gaps used to calculate the gap errors are about 1.35~\mEh{} for [2Fe-2S] and 58.5~\mEh{} for Cu$_2$. These states supply the target 2-RDMs used for excitation rankings and correlation descriptors. The occupations of the Cu$_2$ reference determinant also come from the $M=5000$ state. Supplementary Methods~4 describes the matrices used to construct the orbital paths.

For N$_2$ in the 6-31G basis, freezing two core orbitals leaves an active space of 10 electrons in 16 spatial orbitals. We use integrals from a public sample-based-diagonalization dataset and obtain the target state and reference energy by FCI within this active space.\cite{RobledoMoreno2024SQD,SQDDataRepo} With the dataset's equilibrium distance $R_{\mathrm e}=1.0975135$~\AA{}, we evaluate descriptors at $R/R_{\mathrm e}=1.00$, 1.50, 2.00 and 3.00 (Supplementary Table~21b). Selection calculations use $R/R_{\mathrm e}=2.00$, where retaining $d=5000$ determinants still leaves a substantial residual energy. At equilibrium, the same protocol lies within 5~\mEh{} of FCI before, and within 1~\mEh{} after, the perturbative correction.

For singlet calculations, we use the $(N_\alpha,N_\beta)=(5,5)$ sector for N$_2$, $(11,11)$ for Cu$_2$ and $(15,15)$ for [2Fe-2S]. For triplet calculations, we use $(12,10)$ for Cu$_2$ and $(16,14)$ for [2Fe-2S].

\paragraph{Sampling and refinement settings.}

The principal series use $2\times10^5$ or $2\times10^6$ draws. The series in Figs.~\ref{fig:selection} to \ref{fig:refinement}a use one sampling seed. Orbital-transformation, dephasing and FCI-sampling comparisons include independent repetitions, as specified in Section~\ref{sec:statistics}.

Unless stated otherwise, we use $d=5000$ and follow the refinement through $k=3$. The principal orbital-basis, dephasing and FCI-sampling comparisons use $K=16$, $2\times10^5$ draws and energies at $k=1$. For the dimension scan in Supplementary Table~23, we perform six refinement steps and then evaluate a second-order Epstein-Nesbet correction in a freshly screened candidate space using the same denominator regularization as in determinant selection.\cite{Epstein1926,Nesbet1955,Sharma2017SHCI} The four initial determinant sets in Table~\ref{tab:gaps} use three steps at $d=5000$.

\paragraph{Circuit realizations in the reported comparisons.}

The ranking comparison in Fig.~\ref{fig:selection}b and its random controls use full spin-free generators. The DMRG budget comparison in Fig.~\ref{fig:budgets}a, the refinement comparison in Fig.~\ref{fig:refinement}a and all dephasing comparisons use two opposite-spin rotations per spatial excitation (Supplementary Methods~7).

\paragraph{Hardware measurements and noiseless sample sets.}

\label{sec:hardware}

We obtained samples for the spin-gap calculations on \texttt{ibm\_marrakesh} (Table~\ref{tab:gaps}) and circuit distributions on \texttt{ibm\_fez} and \texttt{ibm\_miami}. The first two processors have heavy-hex connectivity, whereas \texttt{ibm\_miami} has square-lattice connectivity. The mean qubit degrees are 2.26 for \texttt{ibm\_fez} and 3.63 for \texttt{ibm\_miami}. We compiled all circuits with Qiskit optimization level 3, unconstrained layout and transpiler seed 20260728, and applied dynamical decoupling.\cite{Qiskit2024,Viola1998DD} The two-qubit gate count is the total number of CZ, ECR and CX gates after compilation. Ratios of these counts compare the tested compilations under this policy and are not device-independent constants.

Distribution measurements used $10^5$ or $10^6$ shots, with the larger budget collected in ten consecutive $10^5$-shot jobs submitted as one batch. We call the shots of one job, or the pooled shots of one such batch, a record. Unless stated otherwise, each hardware gain $G_{\mathrm{QPU}}$ uses a $K=0$ measurement from the same session. Supplementary Table~17 separates independent records from the four subsamples used in the original $K=0$ comparison on both connectivity types.

We use two measures to distinguish the probability carried by the configurations of a noiseless sample from the fraction of those configurations observed. Let $S$ be the set of distinct configurations in a fixed $2\times10^5$-draw noiseless sample of a circuit, the noiseless sample set. We retain hardware shots with the required numbers of $\alpha$ and $\beta$ electrons. Let $X$ be their set of distinct configurations and $p(x)$ the observed relative frequency of configuration $x$ among these retained shots. We define
\begin{equation}
\Rmass=\sum_{x\in S}p(x),\qquad R_{\mathrm{support}}=\frac{|X\cap S|}{|S|}.
\label{eq:rmass}
\end{equation}
Thus, $\Rmass$ measures probability mass on $S$, conditional on the required electron counts, and $R_{\mathrm{support}}$ measures the fraction of that set seen at least once. We keep $S$ fixed across shot counts. Configurations absent from this finite sample can contribute to $1-\Rmass$ even if they belong to the exact circuit support. Supplementary Methods~8 describes the compilation check, the ideal probability mass and the subsampling of the $10^6$-shot records.
\section{Results}\label{sec:results}

We first compare excitation rankings in [2Fe-2S], then examine how classical refinement, orbital representation and dephasing affect the energy gain. Unless stated otherwise, gains refer to the first refinement step. The principal orbital-basis, dephasing and FCI sampling comparisons use $K=16$, $d=5000$ and $2\times10^5$ draws.

\subsection{Informed excitation selection outperforms random controls in [2Fe-2S]}

\begin{figure}[tbp]
\centering
\includegraphics[width=\linewidth]{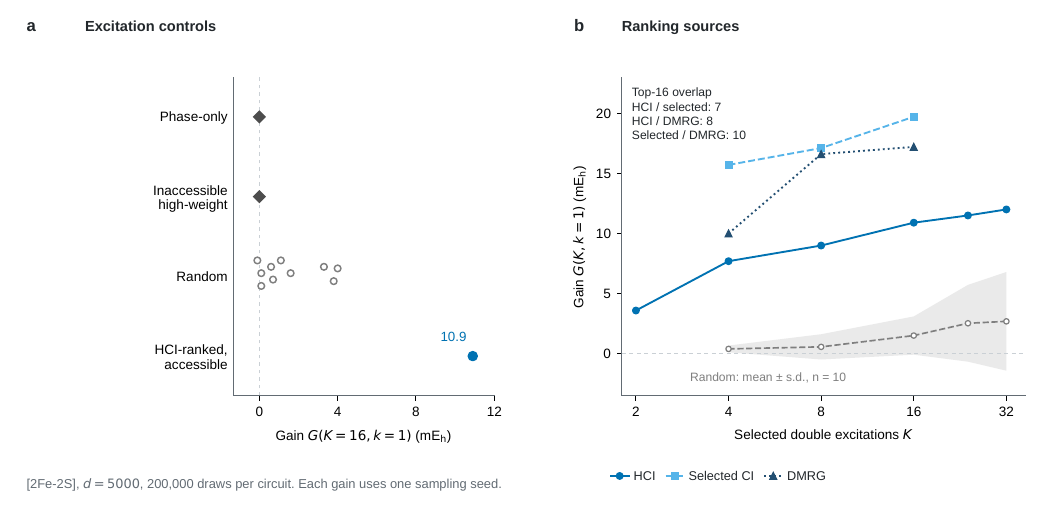}
\caption{\textbf{Ranked excitations give larger gains than random controls in [2Fe-2S].}
All panels show [2Fe-2S] at $d=5000$ after one refinement step, with $2\times10^5$ noiseless draws per circuit. Each gain is from one sampling seed.
\textbf{a}, Gains at $K=16$ for phase-only and inaccessible high-weight controls, ten random circuits and accessible HCI-ranked excitations. Vertical offsets separate the random points.
\textbf{b}, Gains from HCI, selected-CI and DMRG rankings with full spin-free generators.
The grey band shows the mean plus or minus one sample standard deviation over ten random circuits constructed using the HCI control procedure. The inset reports pairwise overlap of the top-16 excitation lists. Lines connect computed settings.}
\label{fig:selection}
\end{figure}

At $K=16$, the HCI-ranked [2Fe-2S] circuit outperforms all ten random circuits (Fig.~\ref{fig:selection}a). Selecting the accessible excitations with the largest weights gives $G=10.9$~\mEh{}, compared with $\langle G_{\mathrm{rnd}}\rangle=1.5\pm1.6$~\mEh{} (mean and sample standard deviation across ten circuits).

The random circuits use the same $K$ and rotation angles, and replace each ranked pair-excitation step with a pair excitation. Matching the number of configurations on which each excitation can act is only approximate. At $K=16$, 33 of the 160 random excitations meet the factor-of-two target. In every comparison, the random excitation can act on at least as many configurations as its ranked counterpart. The median ratio of these counts is 9.0 (Supplementary Methods~2). All 160 random excitations connect occupied to virtual orbitals and act on the reference determinant, as do all 16 ranked excitations (data archive, see Data availability). This comparison does not separate excitation-weight ranking from activity differences.

\FloatBarrier

Large excitation weights alone do not suffice. The inaccessible high-weight control gives $G=0$ because its excitations cannot act on the reference determinant. The phase-only control also gives $G=0$, because a final diagonal phase factor preserves occupation probabilities and, with the same draw stream, the sampled set.

The source of correlation information provides a second test of excitation selection. Figure~\ref{fig:selection}b compares HCI, selected-CI and DMRG rankings using full spin-free generators. Selected CI is grown from Hartree-Fock, whereas the DMRG 2-RDM avoids an explicit determinant expansion. Gains increase with $K$ despite partial top-16 overlap. At $2\times10^6$ draws, the HCI ranking yields fewer sampled determinants but a larger gain than every random control (Supplementary Table~6), so a larger sampled set does not explain its gain.

\begin{figure}[tbp]
\centering
\includegraphics[width=\linewidth]{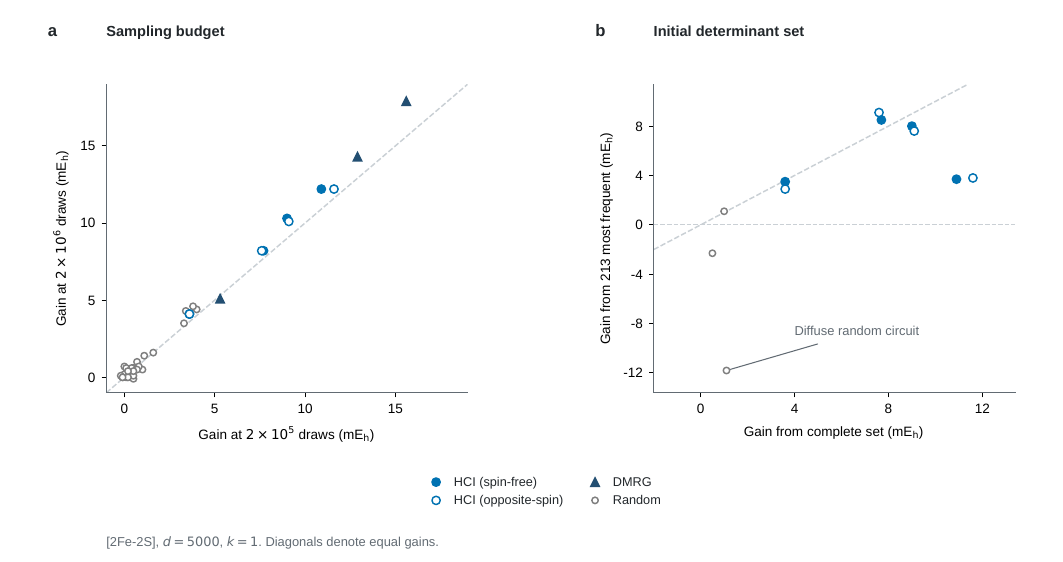}
\caption{\textbf{Sampling budget and the initial determinant set affect the gain.}
Both panels show [2Fe-2S] gains $G(K,k=1)$ at $d=5000$. Each point compares one circuit under two conditions.
\textbf{a}, Gains at $2\times10^5$ and $2\times10^6$ draws for eleven ranked-circuit comparisons and thirty random circuits.
\textbf{b}, Gains from the complete sampled set and its 213 most frequent configurations at $2\times10^5$ draws.
HCI series are shown in both full spin-free and opposite-spin realizations. The DMRG budget pairs use opposite-spin rotations at both draw counts. Diagonals denote equal gains. Each gain uses one sampling seed.}
\label{fig:budgets}
\end{figure}

The HCI and DMRG rankings remain above random controls at tenfold more draws (Fig.~\ref{fig:budgets}a). Truncating the initial set can instead reverse the sign of the gain. For one diffuse random distribution, retaining only the 213 most frequent configurations changes $G=+1.1$~\mEh{} into $G=-11.8$~\mEh{} (Fig.~\ref{fig:budgets}b). This sensitivity motivates keeping the initial-set policy fixed when comparing gains.

\FloatBarrier

\subsection{Classical refinement can largely remove an initial gain}

\begin{figure}[tbp]
\centering
\includegraphics[width=\linewidth]{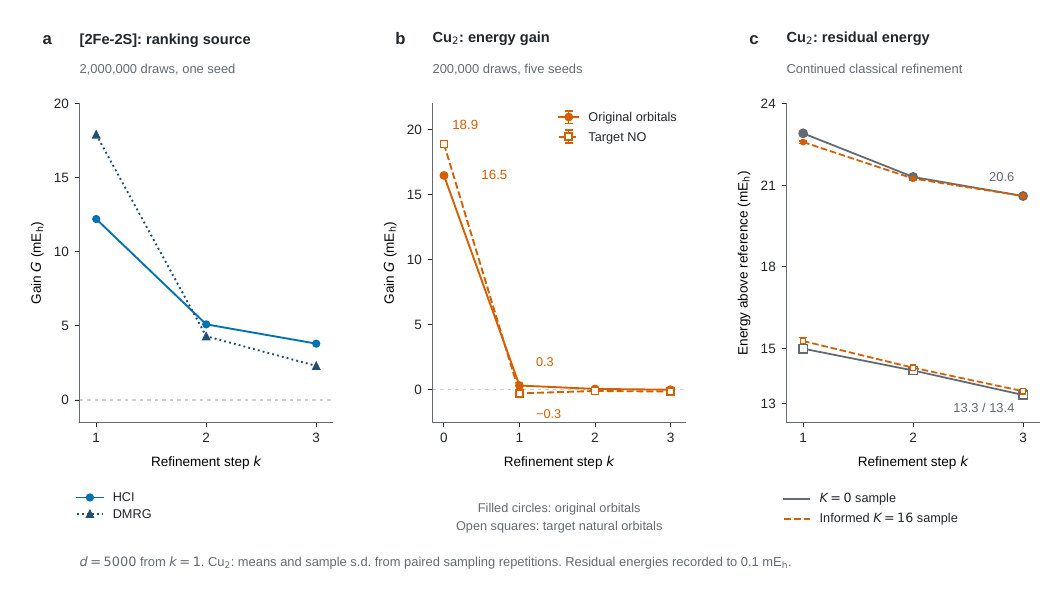}
\caption{\textbf{Classical refinement reduces the initial gain.}
Gains compare the informed $K=16$ circuit with $K=0$ at the same step $k$.
\textbf{a}, [2Fe-2S] gains for HCI and DMRG excitation rankings, using $2\times10^6$ draws and one sampling seed. Both use two opposite-spin rotations per selected excitation.
\textbf{b}, Cu$_2$ gains from $2\times10^5$ draws per circuit.
\textbf{c}, Cu$_2$ energies above the DMRG reference, starting at $k=1$. The $k=0$ residuals lie outside the displayed range (Supplementary Table~8).
In \textbf{b} and \textbf{c}, filled circles denote original orbitals and open squares denote target natural orbitals.
Grey solid and orange dashed lines in \textbf{c} distinguish $K=0$ and informed $K=16$ samples. The paired endpoint annotation lists their residuals in that order.
Cu$_2$ points and error bars show means and sample standard deviations over five sampling seeds, with gains formed within each sampling repetition before averaging.
The subspace dimension $d=5000$ applies from $k=1$. Error bars exclude rounding uncertainty (Section~\ref{sec:statistics}).
Energies exclude perturbative corrections.}
\label{fig:refinement}
\end{figure}

Further refinement changes both the size of the gain and the relative performance of the ranking sources. For [2Fe-2S] (Fig.~\ref{fig:refinement}a), the HCI and DMRG circuits use double excitations of one $\alpha$ and one $\beta$ electron. At $2\times10^6$ draws, DMRG gives the larger gain at $k=1$ ($G=17.9$ against $12.2$~\mEh{}), but the smaller at $k=3$ ($G=2.3$ against $3.8$~\mEh{}). Both gains decrease. Their ordering also reverses with spin-free generators, although by only $0.2$~\mEh{} at $k=3$ (Supplementary Table~12).

In Cu$_2$ (Fig.~\ref{fig:refinement}b,c), refinement nearly removes the gain. With $2\times10^5$ draws, gains at $k=0$ are $G=16.5\pm0.1$~\mEh{} in original orbitals and $G=18.9\pm0.2$~\mEh{} in target natural orbitals (means and sample standard deviations over five sampling repetitions). At $k=1$, these fall to $G=0.3$ and $G=-0.3$~\mEh{}. Energies decrease further, but the gain does not re-emerge through $k=3$.

The single-determinant control shows how much the same refinement procedure achieves without circuit sampling. In both the original and target natural orbitals of Cu$_2$, one refinement step from the reference determinant gives a residual within 0.5~\mEh{} of the residual from every sampled start tested in the same basis (Supplementary Table~8a, pilot run).\\

Because heat-bath screening generates candidates from the current
determinant space and the Hamiltonian rather than from the sampled
configurations, refinement reaches comparable energies from very
different starting sets. Energies after several refinement steps
therefore mainly reflect the classical search, and the contribution
of state preparation must be read at $k=0$ or at the first
refinement step.

Smaller subspace dimensions do not necessarily preserve the initial gain. At $d=2000$, both initial sets fit, yet the $2\times10^5$-draw series gives $G(16,3)=-2.7\pm0.5$~\mEh{} for [2Fe-2S] and $G(16,3)=-1.4\pm0.3$~\mEh{} for Cu$_2$ (Supplementary Table~14).

The subspace dimension does not fix how many candidate determinant pairs refinement evaluates: the informed N$_2$ calculations evaluate 1.2-6.0 times as many candidate determinant pairs as their $K=0$ baselines at the first refinement step (Supplementary Table~2).

We next examine whether errors in the individual state energies cancel when the singlet-triplet gap is calculated (Table~\ref{tab:gaps} and Supplementary Table~23). For Cu$_2$, the perturbatively corrected singlet and triplet errors largely cancel: at $d=2\times10^4$ after $k=6$ refinement steps, $\varepsilon_{\mathrm S}=5.4$~\mEh{} and $\varepsilon_{\mathrm T}=3.5$~\mEh{} give a gap error $\varepsilon_{\mathrm{ST}}=-1.9$~\mEh{}.

\begin{samepage}
In [2Fe-2S], the perturbatively corrected gap error remains more than an order of magnitude larger than the DMRG gap across the tested dimensions, ranging from 15.4 to 24.6~\mEh{} compared with a DMRG gap of about 1.35~\mEh{} (Supplementary Table~23). At $d=5000$ and $k=3$, Hartree-Fock, noiseless-sample and two hardware-sample initial sets all retain gap errors well above the DMRG gap (Table~\ref{tab:gaps}). These results characterize the specified selection procedure, rather than a lower bound on the error attainable in other determinant spaces (Supplementary Table~1).
\par
\end{samepage}

\begin{table}[!htbp]
\refstepcounter{table}\label{tab:gaps}
\noindent\textbf{Table~\thetable{} $\vert$ Singlet-triplet gap errors of \mbox{[2Fe-2S]} for four initial determinant sets.}\par\smallskip
\begingroup\sffamily\setlength{\parindent}{0pt}
\fontsize{8}{10}\selectfont

Gap error is the perturbatively corrected singlet--triplet gap minus the DMRG gap of 1.35~\mEh{}. All four initial sets use $d=5000$ and three refinement steps.

\smallskip
\begin{tabular}{l l r}
\toprule
Initial set & Source & Gap error (\mEh)\\
\midrule
Hartree-Fock determinant & deterministic & $+20.8$\\
Noiseless sample & simulated circuit & $+20.5$\\
Hardware sample, session 1 & \texttt{ibm\_marrakesh} & $+19.3$\\
Hardware sample, session 2 & \texttt{ibm\_marrakesh} & $+19.8$\\
\bottomrule
\end{tabular}

\vspace{6pt}
\begin{minipage}{180mm}
\fontsize{8}{10}\selectfont
The DMRG reference uses bond dimension $M=6000$ (Section~\ref{sec:systems}).
All entries include the screened, denominator-regularized Epstein--Nesbet second-order correction. The hardware samples come from two separate sessions on
\texttt{ibm\_marrakesh}. Supplementary Table~23 gives the dependence on the
subspace dimension.
\end{minipage}
\par\endgroup
\end{table}

\FloatBarrier

\subsection{Orbital representation changes the gain for the same target state}

Across the three systems, we compare the excess gain over random circuits, $\dGK$, with the fraction of accessible excitation weight carried by the $K$ highest-ranked excitations, $C_K$. The target 2-RDM supplies both the ranking and the descriptors in each system (Supplementary Table~21).

\begin{figure}[tbp]
\centering
\includegraphics[width=\linewidth]{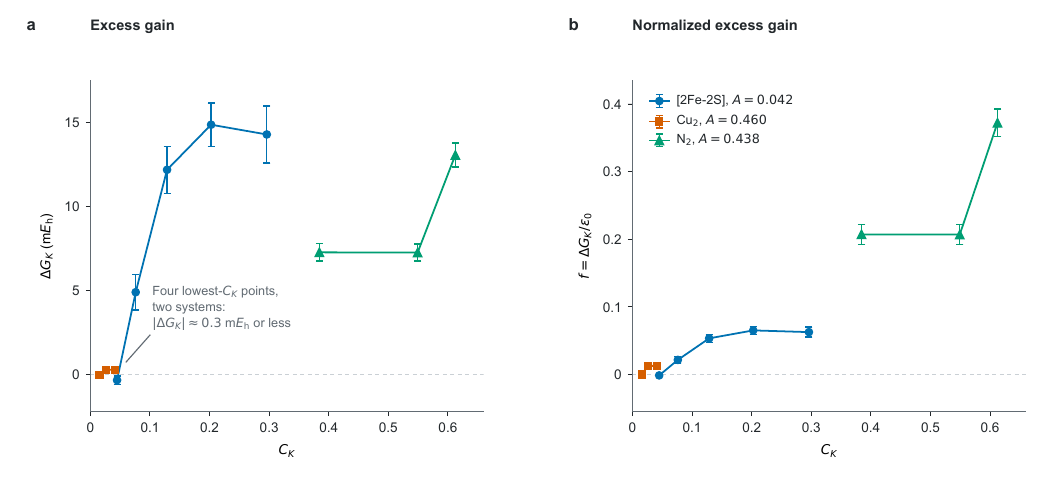}
\caption{\textbf{Excess gain over random controls versus excitation-weight concentration.}
\textbf{a}, Each point compares the ranked-circuit gain with the mean gain of ten random circuits, $\dGK=\Ginf-\langle G_{\mathrm{rnd}}\rangle$. $C_K$ is the fraction of accessible excitation weight carried by the top $K$ excitations (Supplementary Table~21).
\textbf{b}, The same excess gain divided by the baseline energy above the target reference, $f=\dGK/\varepsilon_0$.
Colour and symbol identify the system. The accessible fraction $A$ of each system is given in the key.
Error bars show the sample standard deviation across ten random circuits, divided by $\varepsilon_0$ in \textbf{b}. Each ranked calculation uses one sampling repetition, so these bars describe random-circuit variation only.
Lines connect successive $K$ values within one system as visual guides only.}
\label{fig:descriptors}
\end{figure}

The baseline residuals differ substantially: $\varepsilon_0=228$, 23 and 35~\mEh{} for [2Fe-2S], Cu$_2$ and N$_2$, respectively. We therefore also compare the fraction of this residual recovered beyond random controls, $f=\dGK/\varepsilon_0$ (Section~\ref{sec:orbitals}). Without normalization, $\dGK$ still gives a near-zero Cu$_2$ result and a positive rank association with $C_K$, although at $K=16$ the absolute excess is larger for [2Fe-2S], while N$_2$ recovers a larger fraction of its baseline residual (Fig.~\ref{fig:descriptors}).

At the four lowest values of $C_K$, which span two systems, the ranked-circuit gain lies within about 0.3~\mEh{} of the random-circuit mean (Fig.~\ref{fig:descriptors}a). No fit, trend line or threshold is implied, and points of the same system are not independent. The [2Fe-2S] HCI and 2-RDM rankings give $C_{16}=0.30$ and 0.20, showing that the descriptor depends on the correlated description.

Changing the orbital representation of a single target state provides a controlled test of this association. The block rotations preserve the reference determinant, target energy and natural occupations, while the transformed inputs can change the excitation ranking and the prepared circuit state (Section~\ref{sec:orbitals}). We evaluate $\Ginf$ relative to $K=0$ in each basis.

\begin{figure}[tbp]
\centering
\includegraphics[width=\linewidth]{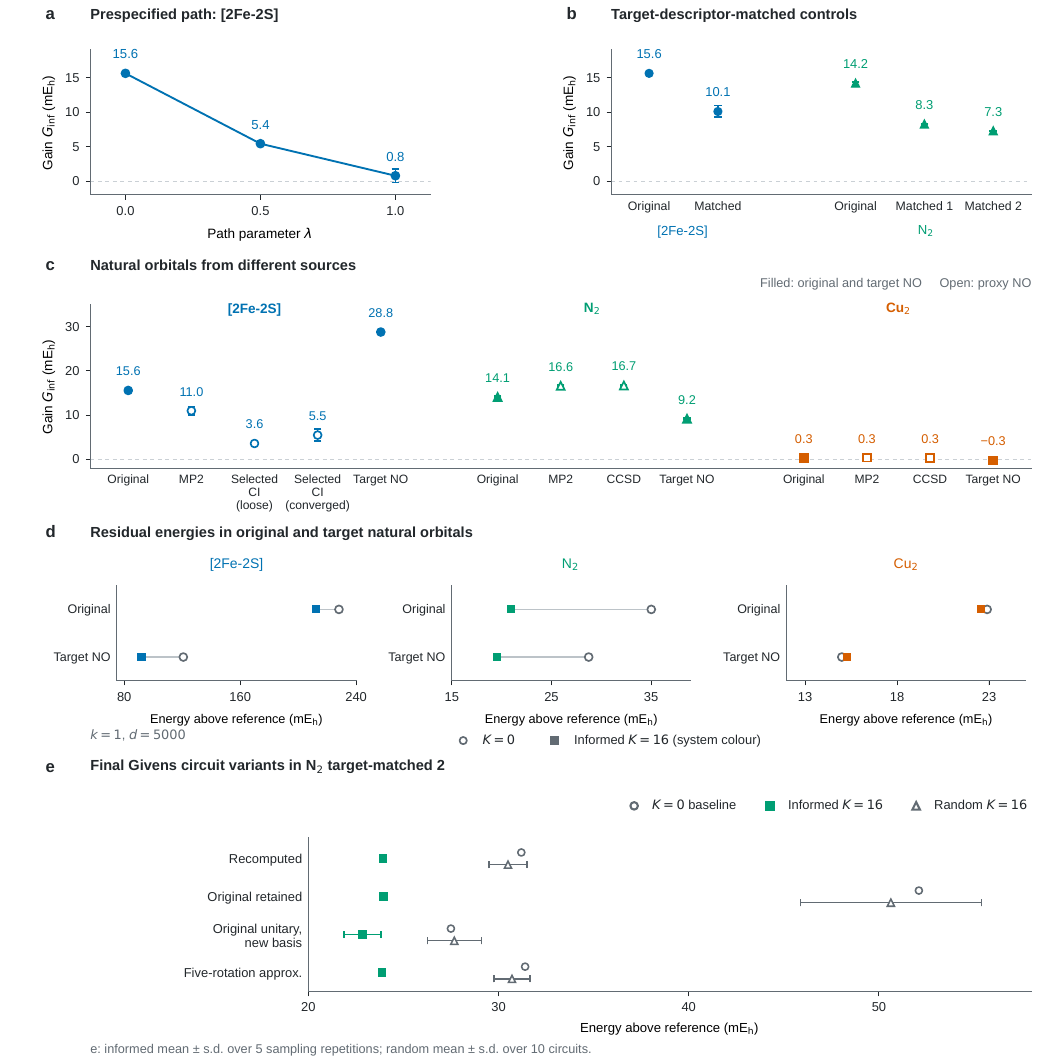}
\caption{\textbf{Energy gains and residual energies across orbital representations.}
Informed circuits use $K=16$. All panels use $d=5000$, $2\times10^5$ noiseless draws per circuit and one refinement step.
\textbf{a}, Three settings of the prespecified [2Fe-2S] path, joined by a line.
\textbf{b}, Original bases and orbital rotations that nearly preserve both the accessible fraction of excitation weight ($A$) and its concentration in the top 16 excitations ($C_{16}$).
\textbf{c}, Thirteen original and natural-orbital bases, with excitations ranked using the target 2-RDM in every basis. Filled markers denote original and target natural orbitals, open markers proxy natural orbitals.
\textbf{d}, Residuals in original and target natural orbitals. Open grey circles denote $K=0$, filled coloured squares informed $K=16$. Horizontal connectors join the two circuits in each basis. Scales differ between systems.
\textbf{e}, Four final Givens circuits in N$_2$ target-matched 2. Informed error bars show standard deviations over five sampling repetitions, random error bars over ten circuits. Each Givens variant uses its own $K=0$ energy from the pilot sample.
In \textbf{a to d}, error bars show standard deviations over five sampling repetitions. Gains in \textbf{a,b} use fixed pilot baselines. Panel \textbf{c} reports averaged paired differences $E_{0,i}-E_{16,i}$, and \textbf{d} uses the same paired series (Section~\ref{sec:statistics}).
Bars may be smaller than markers and exclude uncertainty from rounding residuals to 0.1~\mEh{}.}
\label{fig:orbitals}
\end{figure}

For [2Fe-2S] (Fig.~\ref{fig:orbitals}a), the prespecified three-point path reduces $C_{16}$ while keeping the accessible fraction $A$ within the acceptance limits. The reported descriptors and energies use the converged $M=6000$ target throughout (Section~\ref{sec:orbitals}). Along this path, $C_{16}=0.203$ falls to 0.032 and $\Ginf=15.6\pm0.1$ to $0.8\pm1.0$~\mEh{}.

Two checks help interpret this decline. The fraction of total excitation weight accessible from the reference determinant, $A$, instead rises by 8.3\%. The excess over random controls falls from $\dGK=14.9\pm0.4$ to $1.8\pm0.7$~\mEh{} (Supplementary Table~19).

A random rotation with the generator norm of the path endpoint also lowers the gain, to $\Ginf=3.7\pm0.3$~\mEh{} at $C_{16}=0.074$ (Supplementary Table~19). 
The path changes several basis-dependent inputs together, so it does
not isolate the top-$K$ weight share as the cause of the gain
reduction.

We also checked whether the gain is preserved when $A$ and $C_{16}$ are held nearly fixed (Fig.~\ref{fig:orbitals}b). In N$_2$, both matched rotations lower the gain from 14.2 to about 7-8~\mEh{} while preserving both descriptors within 0.2\%. The [2Fe-2S] rotation retains both within 0.4\% but lowers $\Ginf=15.6$ to 10.1~\mEh{}. The normalized excess $f$ decreases in all three cases (Supplementary Table~19). Their generator norms match the corresponding path endpoints within 0.9\%, controlling the magnitude of the orbital transformation (Supplementary Table~11). The gain therefore changes substantially even when both descriptors and the rotation magnitude are closely matched.

\FloatBarrier

Natural orbitals extend the comparison to rotations that mix occupied and virtual orbitals. They change the reference determinant while preserving the physical target state (Fig.~\ref{fig:orbitals}c,d). Target natural orbitals lower both circuits' absolute energies in every system. All three comparisons meet the inclusion criterion in Supplementary Methods~5. The smallest decrease was 1.3~\mEh{} for N$_2$ at $K=16$. For [2Fe-2S], the informed residual falls from $E_{16}(1)-E_{\mathrm{ref}}=212.6$ to 92.0~\mEh{}.

This improvement in absolute accuracy is accompanied by different changes in the gain. Target natural orbitals increase both $A$ and $C_{16}$ in all three systems, but only [2Fe-2S] gains more from the added excitations. At $k=1$, the paired gain $\Ginf=15.6\pm0.2$ rises to $28.8\pm0.4$~\mEh{} in [2Fe-2S], $\Ginf=14.1\pm0.2$ falls to $9.2\pm0.2$~\mEh{} in N$_2$, and Cu$_2$ remains within 1~\mEh{} of zero. In Cu$_2$ target natural orbitals, the mean $K=16$ residual lies 0.3~\mEh{} above $K=0$, although markers overlap.

Approximate 1-RDMs provide an alternative source of orbitals. MP2 and CCSD natural orbitals raise the N$_2$ gain to $\Ginf=16.6$ and 16.7~\mEh{}, whereas MP2 and both loose and converged selected-CI natural orbitals lower the [2Fe-2S] gain. These approximations supply orbitals through their one-particle reduced density matrices, while the target 2-RDM still supplies the ranking.

In [2Fe-2S], the converged selected-CI natural orbitals lower both refined energies, but the baseline energy falls further, reducing the gain from the added excitations. Converged selected-CI natural orbitals recover 62\% of the reduction in the [2Fe-2S] informed residual obtained with target natural orbitals (Supplementary Table~7). Both Cu$_2$ proxies and the converged selected-CI proxy for [2Fe-2S] recover more than half of the target-natural-orbital reduction for both circuits. Selected-CI proxies were tested only for [2Fe-2S], so no proxy procedure is established across all three systems.

A gain can change because the informed energy changes, because the baseline energy changes, or both. We distinguish these possibilities by varying the final Givens circuit (Fig.~\ref{fig:orbitals}e). We compare recomputing its rotations in each new basis, retaining the original rotations, and expressing the original one-particle unitary exactly in the new basis.

In N$_2$ target-matched 2, retaining the original rotations raises the baseline residual from $\varepsilon_0=31.2$ to 52.1~\mEh{}, while the informed residual remains near $E_{16}(1)-E_{\mathrm{ref}}=23.9$~\mEh{}. The gain therefore rises from $\Ginf=7.3$ to 28.2~\mEh{} through a worse baseline. The mean refined energy of the random circuits also rises, increasing their energy difference from the ranked circuit, $\dGK$, from 6.6 to 26.7~\mEh{}.

Descriptors and gains for all orbital bases and variants of the final Givens circuit are given in Supplementary Tables~19 and 20. Additional orbital paths, approximate-descriptor matching and controls on the final Givens circuit are reported in Supplementary Note~1.

\FloatBarrier

\subsection{Dephasing changes sampled distributions but leaves refined energies equivalent 
}

\begin{figure}[tbp]
\centering
\includegraphics[width=\linewidth]{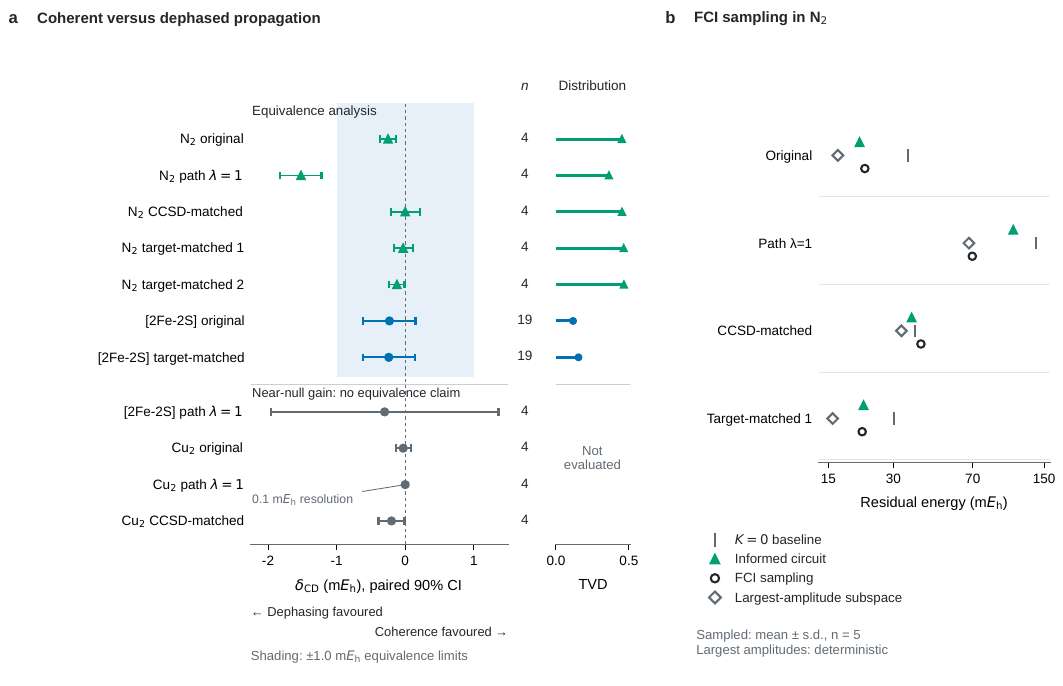}
\caption{\textbf{Dephasing and FCI-sampling comparisons.}
\textbf{a}, Paired mean differences $\dCD=G_{\mathrm{coh}}-G_{\mathrm{deph}}$ after one refinement step. Positive values favour coherence. Error bars are Student 90\% confidence intervals, with the number of non-pilot pairs given in the $n$ column. Shading marks the $\pm1.0$~\mEh{} equivalence margin. For the seven comparisons with $\Ginf>1.0$~\mEh{}, equivalence requires the entire 90\% confidence interval to lie within this band. The equivalence analysis is exploratory (Section~\ref{sec:statistics}). The eligibility rule was introduced after some gains were known, and six of the seven comparisons meet the criterion.
The four near-null comparisons carry no equivalence or non-inferiority claim.
The TVD column gives exact distribution distances after the final Givens circuit and before sampling.
\textbf{b}, N$_2$ energies above the FCI reference at $d=5000$. The baseline circuit, informed circuit and FCI sampling use $2\times10^5$ draws and one refinement step. Markers and error bars show means and sample standard deviations over five sampling repetitions, including the pilot.
Open diamonds show deterministic diagonalization in the $d$ largest-amplitude FCI determinants, without refinement. Vertical offsets separate methods within each basis. Only horizontal position encodes energy, on a logarithmic axis.}
\label{fig:coherence}
\end{figure}

Having established the dependence on orbital representation, we compare coherent and dephased propagation within each basis to assess the contribution of phase coherence during the excitation sequence (Fig.~\ref{fig:coherence}a). The paired calculations differ only by dephasing after each elementary excitation rotation, including the last, with the final Givens circuit unitary in both branches (Fig.~\ref{fig:workflow}b and Section~\ref{sec:circuits}). Each dephasing step preserves the instantaneous determinant probabilities. Removing phase coherence can nevertheless change the distribution produced by subsequent circuit operations, unlike the phase-only control applied after all determinant mixing. For pair excitations, dephasing also acts between the two identical rotations, which lowers the transition probability of a single determinant from 0.087 to 0.044. The test therefore removes coherence within a spatial excitation as well as between excitations (Supplementary Table~11). The exact distributions have $\mathrm{TVD}=0.36$-0.47 for N$_2$ and $\mathrm{TVD}=0.12$-0.15 for [2Fe-2S].

To test whether these distribution changes affect the refined energy, we compare paired gains using $\dCD=G_{\mathrm{coh}}-G_{\mathrm{deph}}$, with positive values favouring coherence. After excluding the pilot sampling repetition, equivalence requires the entire 90\% confidence interval of the paired mean difference to lie within $\pm1.0$~\mEh{}. The seven comparisons with $\Ginf>1.0$~\mEh{} form an exploratory set, selected after some gains were known (Section~\ref{sec:statistics}). Six meet the equivalence criterion. All seven upper bounds are below $+0.5$~\mEh{} (largest, $+0.2$~\mEh{}). The N$_2$ path endpoint instead favours dephasing, with $\dCD=-1.5$~\mEh{} and interval $[-1.8,-1.2]$~\mEh{}.

Cu$_2$ and the [2Fe-2S] path endpoint lie below the gain threshold and carry no equivalence claim. The latter remains inconclusive, with interval $[-2.0,+1.4]$~\mEh{}. The Cu$_2$ path interval is unresolved at the 0.1~\mEh{} recording precision. The tighter margins of 0.5 and 0.75~\mEh{} are subsequent sensitivity analyses: six of the seven above-threshold comparisons meet the 0.75~\mEh{} margin and four the 0.5~\mEh{} margin (Supplementary Table~22a).

\FloatBarrier

Does dephasing change which determinants are sampled, or mainly how often the same determinants appear? Across eight bases, averages over four paired sampling repetitions (excluding the pilot) place 92-98\% of the empirical TVD on configurations observed in both samples. This shared set carries mean probability of at least 0.96 in each branch (Supplementary Table~4).

Refining the shared set tests whether this overlap is sufficient to recover the complete-sample energies (Supplementary Table~16b,c). In the original N$_2$ basis, the refined energy from the shared determinants meets the 1.0~\mEh{} equivalence criterion against both full samples, coherent and dephased. In the original [2Fe-2S] basis, it meets the criterion against the coherent sample. The comparison with the dephased sample remains inconclusive. Retaining the same number of the most frequent N$_2$ configurations also meets this criterion against the full coherent-sample energy, whereas uniformly drawn subsets raise the energy by 5.9 to 190.4~\mEh{} in the four repetitions (Supplementary Table~16c). Refinement may reintroduce configurations outside the shared set. Including the pilot repetition does not change the shared-set interval conclusions (Supplementary Table~5).

The shared-set control retains configurations generated by the full excitation sequence. A more restricted initialization instead applies each selected excitation separately to the reference determinant and passes the resulting configurations directly to selected CI (Supplementary Table~22c). Of four N$_2$ and three Cu$_2$ bases, only original-basis Cu$_2$ approaches the circuit gain: $G_{\mathrm{direct}}=0.3$ against $\Ginf=0.3\pm0.0$~\mEh{} (circuit mean and sample standard deviation over five sampling repetitions). In three of the four N$_2$ bases, $G_{\mathrm{direct}}$ lies between $-27.0$ and $-21.3$~\mEh{}, so the direct initialization gives higher energies than the $K=0$ baseline. This direct initialization therefore does not reproduce the other sampled-circuit results.

A related comparison examines sensitivity to the order of the same excitation operators. Reversing the generators from descending to ascending excitation weight changes the gain by about 2\%, with 90\% bounds on the relative effect of 4.6\% for N$_2$ and 2.8\% for [2Fe-2S] (Supplementary Table~22d). These bounds apply only to the two tested orders.

\subsection{FCI sampling can yield higher energies than circuit sampling at equal sample count and subspace dimension}

Sampling the exact target state tests whether a more accurate input wave function necessarily supplies a more useful determinant set. For N$_2$, we draw determinants from squared FCI coefficients in four orbital bases, keeping the sample count, subspace dimension and refinement procedure fixed (Fig.~\ref{fig:coherence}b).

In the CCSD-matched basis, FCI sampling leaves a larger residual energy ($40.3\pm0.3$~\mEh{}) than the informed circuit ($36.5\pm0.2$~\mEh{}) or the $K=0$ baseline (37.7~\mEh{}).

At the path endpoint, the ordering reverses: the FCI-sampling residual is 69.7~\mEh{}, below 107.8~\mEh{} for the informed circuit and 137.2~\mEh{} for the baseline. The original basis favours the informed circuit by 1.2~\mEh{}, whereas target-matched 1 favours FCI sampling by 0.3~\mEh{}. These descriptive comparisons are not equivalence tests. An exact wave function therefore need not supply the most useful finite sample for this calculation, consistent with previous work.\cite{Reinholdt2025CriticalQSCI,vanRossum2026ImprovedSampling}

Diagonalization in the $d$ largest-amplitude FCI determinants gives lower energies than the sampled and refined calculations in all four tested bases, without refinement. This observed ordering is specific to these comparisons. The determinant spaces are not nested, so it is not a general bound on sampling followed by refinement (Supplementary Methods~1).

\subsection{Measured probability mass and hardware gains}

\begin{figure}[tbp]
\centering
\includegraphics[width=\linewidth]{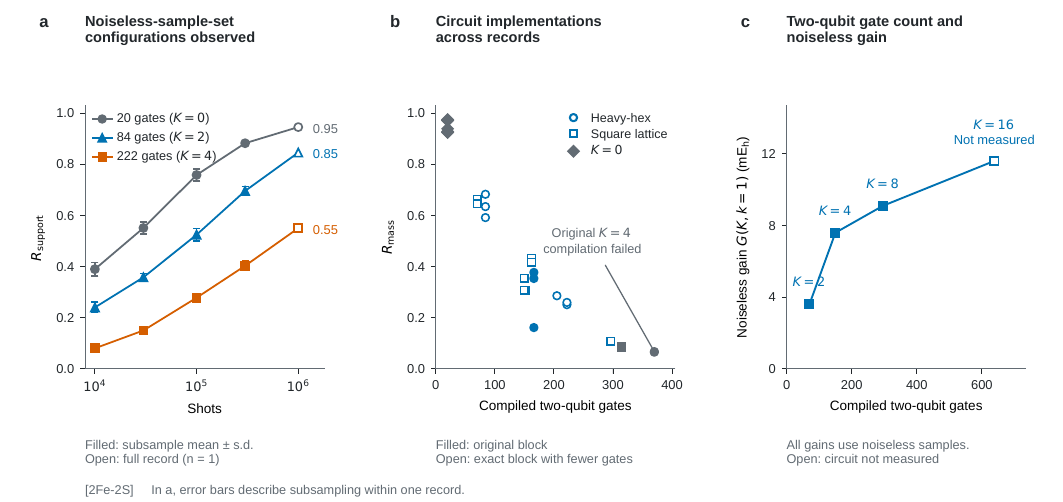}
\caption{\textbf{Observed configurations of the noiseless sample set, measured probability mass and noiseless energy gains.}
\textbf{a}, $R_{\mathrm{support}}$ is the fraction of distinct configurations in a fixed noiseless sample that are observed on hardware. Each series uses one heavy-hex record at the indicated two-qubit gate count. Filled markers show means $\pm$ s.d.\ across disjoint subsamples of that record at each shot count (Supplementary Table~13). Open markers show complete $10^6$-shot records, with no estimated standard deviation.
\textbf{b}, $R_{\mathrm{mass}}$ is the fraction of valid hardware shots that fall in the corresponding fixed noiseless set. Each point represents one of 27 hardware records. Circles and squares denote heavy-hex and square-lattice connectivity. Filled and open markers denote original excitation blocks and exact blocks with fewer gates, respectively. Grey diamonds are $K=0$ baselines. Grey $K=4$ points at 314 and 370 gates are failed-compilation diagnostics.
\textbf{c}, Noiseless gain against compiled two-qubit gate count for the hardware-realizable circuit family at $k=1$. The open $K=16$ marker denotes a compilation that was not measured on hardware. Lines guide the eye.}
\label{fig:hardware}
\end{figure}

Hardware measurements of [2Fe-2S] connect the distribution comparisons to device behaviour (Fig.~\ref{fig:hardware}). We first compare measured samples with their noiseless counterparts, then assess the energy gains. We distinguish $R_{\mathrm{support}}$, the fraction of a fixed noiseless sample set observed at least once, from $\Rmass$, the measured probability on that set, conditional on the correct numbers of $\alpha$ and $\beta$ electrons.

More shots reveal more configurations of the noiseless sample set without appreciably changing their measured probability mass. Across five budgets from $10^4$ to $10^6$ shots, $\Rmass$ changes by less than 0.004 in each of the three main-figure records, remaining near 0.97, 0.68 and 0.27 at 20, 84 and 222 two-qubit gates (Supplementary Table~13). Each of the three reference sets captures more than 99.9\% of the ideal circuit probability (Supplementary Methods~8). At 84 gates, $R_{\mathrm{support}}=0.52\pm0.02$ in $10^5$-shot subsamples rises to 0.85 in the complete record (Fig.~\ref{fig:hardware}a). At 222 gates, it reaches only 0.55 after $10^6$ shots. Subsample uncertainties describe variation within one record.

Circuits using exact double-excitation blocks with fewer gates require 150-222 two-qubit gates at $K=4$, giving $\Rmass=0.25$-0.43 across records (Fig.~\ref{fig:hardware}b). These compilations pass the noiseless distribution check. Original compilations at 314-370 gates fail this check and serve only as compilation diagnostics (Supplementary Table~17).

\FloatBarrier

The energy calculations show why probability mass on the noiseless sample set and gain require separate assessments. At $K=2$, four sessions give $G_{\mathrm{QPU}}=-0.6\pm3.7$~\mEh{} (mean and sample standard deviation, Supplementary Table~15), compared with $G_{\mathrm{ideal}}=3.6$~\mEh{}. The largest single-session gain is 3.9~\mEh{}. $G_{\mathrm{QPU}}/G_{\mathrm{ideal}}$ therefore does not measure retained probability mass.

After one refinement step, the $K=0$ hardware baseline is about 6~\mEh{} lower than its noiseless counterpart in all four sessions, a shift larger than the 3.6~\mEh{} noiseless gain from adding two excitations (Table~\ref{tab:hardware}). The hardware samples contain several times more distinct valid configurations than the noiseless sample, roughly 600 to 1000 against about 200, although they have fewer valid shots. The five disjoint Givens pairs in each spin sector determine the exact support of the ideal $K=0$ circuit. For each session, we identified the distinct valid hardware configurations absent from two million noiseless draws. Depending on the session, 98.6-99.8\% of these configurations had exactly zero probability in the ideal $K=0$ circuit. The simplest explanation is that errors add configurations that refinement can use, although we did not test this with a separate control. A hardware gain therefore does not show how much of the noiseless gain survives on the device.\\

\begin{table}[!htbp]
\refstepcounter{table}\label{tab:hardware}
\noindent\textbf{Table~\thetable{} $\vert$ Hardware and noiseless $K=0$ samples of \mbox{[2Fe-2S]} and residual energies after one refinement step.}\par\smallskip
\begingroup\sffamily\setlength{\parindent}{0pt}
\fontsize{8}{10}\selectfont

\begin{tabular}{l r r r r r r r r}
\toprule
 & \multicolumn{4}{c}{$K=0$ sample} & \multicolumn{4}{c}{Energies at $k=1$ (\mEh)}\\
\cmidrule(lr){2-5}\cmidrule(lr){6-9}
Sample & Shots & Valid shots & Distinct valid & Absent from $2\times10^6$ & $K=0$ & Baseline & $K=2$ & $G(2,1)$\\
 & & & configurations & noiseless draws & residual & shift & residual & \\
\midrule
\texttt{ibm\_fez}, session r1 & $10^5$ & 50\,287 & 623 & 462 & 221.8 & 6.4 & 222.4 & $-0.6$\\
\texttt{ibm\_fez}, session r2 & $10^5$ & 51\,118 & 587 & 424 & 222.5 & 5.7 & 218.6 & $+3.9$\\
\texttt{ibm\_fez}, session r3 & $10^5$ & 43\,090 & 744 & 580 & 221.8 & 6.4 & 226.9 & $-5.1$\\
\texttt{ibm\_miami}, session m1 & $10^5$ & 39\,513 & 1038 & 874 & 221.4 & 6.8 & 222.0 & $-0.6$\\
\addlinespace
Noiseless sampling & $2\times10^5$ & 200\,000 & 213 & 0 & 228.2 & --- & 224.6 & $+3.6$\\
\bottomrule
\end{tabular}

\vspace{6pt}
\begin{minipage}{180mm}
\fontsize{8}{10}\selectfont
Each hardware row is one session with $10^5$ shots per circuit. The first four data columns describe its $K=0$ sample. Valid shots have the required numbers of $\alpha$ and $\beta$ electrons. The fifth column counts distinct valid configurations that do not occur in $2\times10^6$ noiseless draws of the $K=0$ circuit. Residuals are variational energies relative to $E_{\mathrm{ref}}=-116.6056\,E_{\mathrm h}$ at $d=5000$ after one refinement step. The baseline shift is the noiseless $K=0$ residual minus the hardware $K=0$ residual. Each gain pairs the $K=0$ and $K=2$ measurements of one session (Supplementary Table~15). The noiseless row is the sample that defines $\varepsilon_0$.
\end{minipage}
\par\endgroup
\end{table}

Noiseless gains increase with the two-qubit gate count in this family (Fig.~\ref{fig:hardware}c), but the lowest available $K=16$ compilation requires 638 two-qubit gates and was not measured. The larger [2Fe-2S] gain in target natural orbitals at $K=16$ prompted us to ask whether these orbitals could yield a gain large enough for a hardware test with fewer excitations. At $K=2$, 4 and 8, the noiseless gains range from $-6.2$ to $-5.2$~\mEh{} and fall below the prespecified threshold. The gain becomes positive only at $K=16$ (Supplementary Table~10).

\section{Discussion}

In [2Fe-2S], the 16 ranked double excitations outperformed every
random control, and at the higher sampling budget the ranked circuit
achieved this with fewer distinct determinants than any of the
random circuits. An important point to stress is that the advantage
lies in which determinants the circuit makes likely, not in how many
it produces. In fact, this is what the ranking criterion is designed
to do, since excitations with large weights connect determinant
pairs that both carry large coefficients in the correlated
description.

The orbital-basis comparisons show that the same target state can
support very different gains. Along the prespecified [2Fe-2S] path,
the gain nearly disappeared, and the refined spaces obtained with
and without the ranked excitations became almost identical. In other
words, in that basis the classical search converged to nearly the
same determinant space with or without the sampled head start. We
believe the reason is that the rotation spreads the excitation
weight over many double excitations, so that no small selected set
carries information that heat-bath screening would not recover on
its own. Interestingly, rotations that kept both descriptors nearly
fixed still lowered the gain. The two descriptors tell us how much
excitation weight is accessible and how much of it the leading
excitations carry. They do not tell us which determinants those
excitations reach, nor how the excitations compose along the
sequence, and the gain evidently depends on this finer
basis-dependent structure. Notice also that target natural orbitals
lowered the absolute energies in all three systems but raised the
gain only in [2Fe-2S]. The orbital basis is therefore a design
choice of the whole calculation rather than a nuisance parameter.

Several observations concern the measurement of a gain rather than
the circuits themselves. Since a gain is a difference of two
energies, it can grow simply because the baseline deteriorates. This
is exactly what happened in N$_2$, where changing only the final
Givens circuit raised the gain almost entirely by worsening the
baseline. We therefore report both residuals, not their
difference alone. Similarly, classical refinement largely erased the
initialization. In Cu$_2$, a single refinement step reached the
sampled energies even from the reference determinant alone, so the
contribution of state preparation has to be read at $k=0$ or $k=1$.
Finally, sampling the exact FCI state gave higher refined energies
than the ranked circuit in two of the four bases tested. One reason
is that a finite sample reads a distribution inefficiently, as
repeated draws of the most probable determinants spend budget
without enlarging the determinant set.

At first sight, it may seem surprising that dephasing changed the
sampled distributions and yet six of the seven comparisons with an
informed gain above 1~\mEh{} gave equivalent refined energies. This
outcome is, however, consistent with the structure of the method.
The occupation measurement is diagonal in the determinant basis, and
the classical diagonalization determines the subspace coefficients
variationally, independent of the measured frequencies and phases.
Coherence can therefore act only through the composition of the
sampled determinant set. Notice that the dephased branch is at the
same time an explicit classical sampler for this circuit family, a
random walk over determinants followed by sampling of a rotated
Slater determinant at polynomial cost per
draw.\cite{Sun2023FermionSampling} We simulated both branches
classically and did not compare runtimes.

On the hardware side, the $K=0$ baseline fell about 6~\mEh{} below
its noiseless counterpart in all four [2Fe-2S] sessions, which is
more than the noiseless gain we sought to resolve, and the shortest
compilation of the 16-excitation circuit was studied only in
simulation. The simplest reading of the baseline shift is that
device noise itself supplies configurations that refinement can use.
A measured energy then reflects the noise of the device as well as
the programmed circuit, and separating the two requires paired
noiseless and same-session baselines of the kind used here.

We believe these mechanisms carry consequences beyond our three
systems. For sample-based methods, the relevant figure of merit of a
prepared state is not its fidelity to the target but the energy
utility of the determinant distribution it induces at a finite draw
count, in line with recent critical assessments of
QSCI.\cite{Reinholdt2025CriticalQSCI,vanRossum2026ImprovedSampling}
Since refinement erases much of the initialization, energies
reported after extensive classical post-processing do not by
themselves attribute any part of the result to the quantum input.
Moreover, demonstrations that coherence improves sample-based
energies should be benchmarked against the dephased sampler at
matched draw counts and subspace dimensions. On the other hand, our
descriptor and natural-orbital results also indicate where circuit
sampling has room to contribute, namely in bases where the
accessible excitation weight is carried by a small number of double
excitations, which the choice of orbitals can promote.

\section{Conclusions}

In this work, we have examined how informed excitation selection,
the orbital basis, the final Givens circuit, phase coherence and
classical refinement affect the CI energy obtained from circuit
samples at a fixed budget. We have shown that informed selection can
help, as in [2Fe-2S], where 16 ranked double excitations
outperformed every random control. 
However, the same target state gave gains between 0.8 and
28.8~\mEh{} depending on the orbital basis. In N$_2$ the gain rose
from 7.3 to 28.2~\mEh{} when only the final Givens circuit changed,
and in Cu$_2$ a single classical refinement step reduced a
16.5~\mEh{} gain to 0.3~\mEh{}.
Target natural orbitals lowered the absolute energies of both
circuits in all three systems, while rotations that preserved both
correlation descriptors still changed the gain.

We have also tested the role of phase coherence. Removing it between
the excitation rotations changed which determinants were sampled and
how often, yet in the seven exploratory comparisons where the
informed circuit gained more than 1~\mEh{}, we could resolve no
further energy lowering from retaining coherence. As was discussed
in the text, the corresponding dephased circuits can be sampled
classically at polynomial cost per draw. Similarly, sampling the exact FCI state instead of the circuit gave
higher refined energies in two of the four bases tested, so the
accuracy of the input state does not by itself determine the
usefulness of its samples. \\

In summary, we have shown that a fixed-budget energy gain is a
property of the complete calculation rather than of the target state
alone. It can be created by a worsened baseline, erased by classical
refinement and moved in either direction by the orbital
representation. Attributing a gain to state preparation therefore
requires a control for each of these steps, with the classically
samplable dephased branch serving as the natural reference for
coherence.

On present hardware, the noise-induced shift of the baseline energy
exceeded the gain we sought to resolve, and noise itself acted as a source of configurations for the classical refinement.
In the future, lower-noise processors could help determine whether
longer coherent circuits sample energetically important determinants
more often than their dephased counterparts, and whether this lowers
the molecular energy after classical refinement.

\subsection*{Data availability}

The data archive \texttt{paper\_data} contains the measured configuration sets from every hardware session, noiseless circuit-sampling histograms at both draw budgets, the reference energies and the density matrices used for ranking, natural-orbital construction and descriptor evaluation, and the per-circuit selected-CI energies underlying every figure and table. It also contains the orbital-transformation matrices and construction records, the natural-orbital and reference-determinant-start controls, orbital-entropy data, paired coherent and dephased calculations, FCI-sampling results, basis-transformed Givens circuits and available dated design records. The archive also contains the primary Cu$_2$ refinement logs through $k=3$ and their verification tables, and the hardware shot-budget subsamples, aggregates and reference reconciliation. The archive additionally contains the common-realization ranking series and subspace-dimension scan, including construction metadata and per-seed refinement results. The prespecification index distinguishes documented decisions from claims whose timing is not established by the available records. The circuit-realization index identifies documented realizations and those not recorded.

The archive is available as the \texttt{paper\_data} directory of the
repository at \url{https://gitlab.com/jik.jiri/paper_a} (release v1.0).

\subsection*{Code availability}

The state-preparation circuits, exact sampling including the sparse-representation simulator, excitation-weight analysis, descriptor evaluation, orbital-transformation design and matching, natural-orbital construction, dephased sampling, statistical evaluation and the set-based selected-CI post-processing used here are included in the code archive \texttt{paper\_code}. The Cu$_2$ refinement-table generator and the hardware subsampling, aggregation and reference-reconciliation scripts are included in the corresponding data folders.
The code archive is available as the \texttt{paper\_code} directory of
the same repository.

\subsection*{Acknowledgements}
This work was supported by the Ministry of Education, Youth and Sports of the Czech Republic through the e-INFRA CZ (ID:90254). Computational resources were provided by the IT4Innovations National Supercomputing Center on the Karolina supercomputer under project OPEN-36-25. J.B. acknowledges internal research support from the J. Heyrovský Institute of Physical Chemistry of the Czech Academy of Sciences (project ID 997926). L.V. acknowledges support from the Czech Science Foundation (Grant No. 25-18486S). We acknowledge the use of IBM Quantum services for this work. The views expressed are those of the authors, and do not reflect the official policy or position of IBM or the IBM Quantum team.

\subsection*{Competing interests}
The authors declare no competing interests.

\subsection*{Additional information}
Supplementary Information is provided as a separate document accompanying this preprint.

\bibliographystyle{unsrtnat}
\bibliography{references}
\end{document}